\pdfoutput=1
\documentclass[compsoc,conference,a4paper,10pt,times]{IEEEtran}
\usepackage{booktabs}
\usepackage{threeparttable}
\usepackage{graphicx}
\usepackage{enumitem}
\usepackage{xcolor}
\usepackage{xspace}
\usepackage{multirow}
\usepackage{listings}
\usepackage{cite}
\usepackage{comment}
\usepackage{hyperref}
\usepackage{amssymb,amsmath}
\usepackage{tcolorbox}
\newtcolorbox{takeaway}{
    colback=gray!8, colframe=gray!40,
    boxrule=0.5pt, arc=5pt,
    boxsep=2pt, left=3pt, right=3pt, top=3pt, bottom=3pt
}
\newcommand{\circled}[1]{%
    \textcircled{\raisebox{-0.5pt}{\footnotesize #1}}}
\begin{document}
\title{SPECPLC: Hardware-Aware Safety Specification Generation and Validation for Programmable Logic Controllers}

\author{\IEEEauthorblockN{Samin Y. Chowdhury\IEEEauthorrefmark{1},
Luis Garcia\IEEEauthorrefmark{2},
Mu Zhang\IEEEauthorrefmark{2},
Selcuk Uluagac\IEEEauthorrefmark{1},
Weidong Zhu\IEEEauthorrefmark{1},
Ruimin Sun\IEEEauthorrefmark{1}}
\IEEEauthorblockA{\IEEEauthorrefmark{1}Florida International University\\
\{schow042, suluagac, weizhu, rsun\}@fiu.edu}
\IEEEauthorblockA{\IEEEauthorrefmark{2}University of Utah\\
la.garcia@utah.edu, muzhang@cs.utah.edu}}

\definecolor{jsonbg}{RGB}{248,249,250}
\definecolor{jsonframe}{RGB}{170,178,185}
\definecolor{jsonstring}{RGB}{35,75,115}
\definecolor{jsonkeyword}{RGB}{125,65,45}

\lstdefinelanguage{json}{
    morestring=[b]",
    stringstyle=\color{blue!50!black},
    morekeywords={true,false,null},
    sensitive=true
}

\lstdefinestyle{jsonstyle}{
    language=json,
    basicstyle=\ttfamily\footnotesize\color{black},
    morekeywords={origin_family,summary,predicate,op,if,then,guard,postcondition,validation, constraint,applies_when,
        at,expression,left,right,variable,variables,
        semantic_check,status,scope,D,Q,RES, id, component, field, condition, semantics, category, mapping, family, rule, edge, relation, value, unit, sources, document, page, quote, scope_quote, evidence_status},
    keywordstyle=\color{blue}\bfseries,
    morestring=[b]",
    stringstyle=\color{black},
    sensitive=true,
    frame=single,
    rulecolor=\color{gray!60},
    framesep=3pt,
    showstringspaces=false,
    breaklines=true,
    breakindent=2em,
    columns=fullflexible,
    keepspaces=true,
    numbers=none,
    captionpos=b
}

\lstdefinelanguage{ST}{
  morekeywords={PROGRAM, VAR, END_VAR, IF, THEN, ELSE, ELSIF, END_IF, END_PROGRAM, AND, NOT, FUNCTION_BLOCK, END_FUNCTION_BLOCK, VAR_INPUT, VAR_OUTPUT},
  sensitive=true,
  morecomment=[l]{//},
  morestring=[b]"
}

\lstset{
  language=ST,
  basicstyle=\footnotesize\ttfamily,
  keywordstyle=\color{blue}\bfseries,
  commentstyle=\color{gray},
      showstringspaces=false,
    showspaces=false,
    showtabs=false,
  stringstyle=\color{gray!60!black},
  columns=flexible,
  keepspaces=true,
  breaklines=true,
  frame=single,
  captionpos=b,
  aboveskip=6pt,
  belowskip=6pt,
  xleftmargin=1em,
  xrightmargin=1em,
  framexleftmargin=0.5em,
  framexrightmargin=0.5em,
  tabsize=2
}

\lstdefinelanguage{json}{
    basicstyle=\ttfamily\small,
    showstringspaces=false,
    frame=none,
    breaklines=true
}

\newcommand{\sysname}{\texttt{SPECPLC}\xspace}
\newcommand{\cmark}{\ensuremath{\checkmark}}
\newcommand{\xmark}{\ensuremath{\times}}
\newcommand{\blue}[1]{{\textcolor{blue}{#1}\xspace}}
\newcommand{\rs}[1]{{\textcolor{red}{ruimin:#1}\xspace}}
\newcommand{\muzhang}[1]{{\textcolor{blue}{Mu: #1}\xspace}}
\newcommand{\samin}[1]{{\textcolor{brown}{\textbf{samin}: #1}\xspace}}
\newcommand{\wz}[1]{{\textcolor{blue}{[Weidong: #1]}\xspace}}

\newcommand{\mypara}[1]{\vspace{5pt}\noindent\textbf{#1}}
\newcommand{\mysubpara}[1]{\vspace{3pt}\textit{#1}}

\maketitle

\begin{abstract}

Programmable Logic Controllers (PLCs) operate at the core of industrial control systems, where unsafe outputs can cause physical damage and costly downtime. Detecting unsafe PLC behavior requires safety properties that capture both program semantics and the operating constraints of the underlying hardware. Existing specification generation approaches primarily derive properties from program logic, execution traces, or user-provided requirements, without systematically accounting for hardware-specific operating constraints and their interactions with PLC program semantics. As a result, a PLC program that operates safely on one hardware platform may violate safety constraints on another. We present \sysname, a framework for hardware-aware safety specification generation and validation of PLC programs. \sysname derives program-level safety properties, integrates vendor-documented hardware profiles through program–hardware semantic mapping, and constructs deployment-specific safety properties. It further translates these properties into executable oracles to discover safety violations through fuzzing under varying inputs, hardware configurations, and execution timings. We evaluate \sysname on 190 Structured Text (ST) programs across 14 PLC hardware models. Compared with existing specification generation approaches, \sysname achieves high precision and coverage, improves recall by 39.06 percentage points over the strongest baseline, and correctly adapts 74\% of hardware-dependent safety properties across deployments. Using the generated executable properties, \sysname detected 681 bug–PLC pairs across 14 emulated PLC configurations, a 21.17\% increase over ICSQuartz extended with the same hardware profiles.
\end{abstract}

\begin{IEEEkeywords}
programmable logic controllers, industrial control systems,
safety specification generation, fuzzing, cyber-physical security
\end{IEEEkeywords}

\section{Introduction}

Programmable Logic Controllers (PLCs) serve as the backbone of industrial cyber-physical systems, controlling critical infrastructure such as manufacturing lines, water treatment facilities, and power distribution networks~\cite{stouffer2023guide, sehr2020programmable}. PLCs continuously monitor sensor inputs and issue control commands to actuators, directly governing physical processes in real time. 
Vulnerabilities in PLC software can have consequences beyond the digital domain, as malicious inputs or faulty control logic may trigger unsafe physical operations, equipment damage, or large-scale operational disruptions~\cite{sun2021sok}.

Ensuring the safety of PLC programs is challenging due to their tight coupling with physical processes and hardware-specific execution semantics.
Unlike typical software, PLC programs commonly execute in cyclic scan loops, where each cycle samples inputs, evaluates control logic, and updates outputs.
Program behavior may depend on input histories, retained states, task intervals, and scan-cycle timing.
Moreover, the physical interpretation of an output depends on its channel mapping, numerical representation, and the operating constraints of the associated hardware.
An output that is valid within the program's data-type domain may therefore exceed the permissible operating range of the underlying hardware.
Consequently, the same PLC program may satisfy the safety requirements of one hardware configuration but violate those of another, even when it compiles and executes successfully.

Despite extensive research on PLC security~\cite{lopez2024sok, conti2021survey, sun2021sok, alsabbagh2023security, ma2022towards, govil2017ladder}, constructing applicable safety specifications remains challenging.
Existing safety analysis frameworks, such as PLCverif~\cite{darvas2019plcverif}, VetPLC~\cite{zhang2019vetplc}, and Ta'veren~\cite{dong2026discovering}, rely on externally provided safety properties or policies.
Constructing such specifications requires domain knowledge of both the control logic and the deployment environment, making the process labor-intensive and difficult to scale.
Furthermore, specifications developed for one deployment may become inappropriate when the underlying hardware or execution assumptions change.

To reduce the manual burden of specification construction, existing approaches infer invariants from program semantics and execution traces~\cite{abbas2024sain, yang2020plc}, or leverage LLMs to automate specification generation~\cite{wen2024enchanting}.
These approaches provide valuable insights into program behavior but do not necessarily establish whether the inferred properties reflect the operating constraints of the target hardware.
Meanwhile, recent PLC fuzzing frameworks, such as ICSQuartz~\cite{villaicsquartz}, incorporate PLC-specific execution characteristics to improve vulnerability discovery.
However, exploring program behavior and determining whether an observed behavior violates deployment-specific safety requirements are distinct problems.

Systematically constructing and validating hardware-aware PLC safety specifications remains challenging due to three fundamental gaps.
\textbf{\emph{(1) Specification gap.}}
PLC program logic describes implemented behavior but does not necessarily encode the permissible operating ranges of the underlying hardware.
Similarly, properties inferred from execution traces characterize observed behavior, which may itself violate documented hardware constraints.
Conversely, hardware manuals describe operating limits but do not directly identify the program variables and operations to which these limits apply.
\textbf{\emph{(2) Deployment gap.}}
PLC programs can be deployed across heterogeneous platforms with different I/O mappings, numerical representations, operating limits, and execution semantics~\cite{benkraouda2023towards, wang2023k}.
Safety properties established for one deployment may therefore be incomplete or incorrect for another.
Addressing this gap requires systematically associating program entities with the constraints and semantics of the target hardware configuration.
\textbf{\emph{(3) Execution gap.}}
Safety violations may manifest only under particular input sequences, retained program states, task intervals, or scan-cycle timings.
Conventional failure indicators, such as crashes and runtime errors, are insufficient to identify such violations, as a PLC program may execute successfully while producing outputs outside documented operating ranges.
Detecting these violations requires executable safety properties and testing that accounts for deployment-specific execution conditions.

Addressing these gaps requires an approach that integrates PLC program semantics with documented hardware constraints, establishes their relationships for different deployment configurations, and translates the resulting safety properties into executable checks for violation discovery.

\textbf{Our Approach.}
We present \sysname (Figure~\ref{fig:arch}), a framework for hardware-aware safety specification generation and validation of PLC programs.
\sysname first derives program-level safety properties by analyzing three types of Structured Text (ST) semantics: assignments, control flow, and function and function-block call instances.
It further incorporates hardware profiles that characterize the execution semantics, hardware semantics, and platform compatibility of target PLC configurations.
These profiles are constructed through LLM-assisted extraction from vendor documentation followed by manual validation, and can be reused across programs targeting the same hardware configuration.
To reconcile program-level properties with hardware-specific constraints, \sysname establishes explicit semantic mappings between program entities and hardware resources, numerical representations, execution behavior, function blocks, persistent states, and hardware events.
These mappings enable \sysname to generate deployment-specific safety properties and adapt them when the same PLC program is deployed under different hardware configurations. To assess the security utility of the generated safety properties, \sysname translates them into executable oracles that monitor PLC outputs during program execution.
It employs scan-cycle-aware, coverage-guided fuzzing to explore input sequences while preserving program state across successive execution cycles.
Beyond input mutation, \sysname evaluates program behavior under different hardware profiles and execution configurations, including varying task intervals and scan-cycle timings.
The executable oracles identify safety violations even when the program executes without crashes or runtime errors.
Each detected violation is associated with its triggering input sequence, execution conditions, violated safety property, and applicable hardware constraint, facilitating subsequent validation and root-cause analysis.

We evaluate \sysname on 190 ST programs across 14 PLC hardware models and their associated hardware profiles.
Our evaluation addresses three research questions:
\textbf{RQ1 (Effectiveness)}: How effective is SPECPLC in generating accurate and comprehensive safety specifications compared with existing approaches?
\textbf{RQ2 (Design Choices)}: How do different design components and configurations affect SPECPLC's specification generation effectiveness?
\textbf{RQ3 (Security Utility)}: How effective are SPECPLC-generated executable safety specifications in discovering PLC safety violations under varying inputs and deployment conditions?

Our evaluation shows that \sysname achieves 94.76\% coverage, 96.42\% precision, and 81.67\% recall in safety specification generation, improving recall by 39.06 percentage points over the strongest baseline.
The ablation results demonstrate the importance of integrating program-level properties with hardware-specific knowledge, while the cross-hardware evaluation confirms \sysname's ability to adapt safety specifications across deployment configurations.
Using the generated executable properties, \sysname detects 681 bug--PLC pairs across 14 emulated PLC configurations, 21.17\% more than ICSQuartz extended with the same hardware profiles.

This paper makes the following contributions:

\begin{itemize}
    \item \textbf{Hardware-aware safety specification generation.}
    We develop an approach that integrates program-level safety properties with documented hardware constraints through explicit semantic mapping, enabling deployment-specific safety specification generation across heterogeneous PLC configurations.

    \item \textbf{Execution-aware safety falsification.}
    We develop a specification-driven testing framework that translates generated safety properties into executable oracles and discovers safety violations under varying input sequences, hardware configurations, and execution conditions.

    \item \textbf{Comprehensive empirical evaluation.}
    We evaluate \sysname on 190 ST programs across 14 PLC hardware models, compare its specification generation effectiveness against existing approaches, assess the contributions of its individual design components, and demonstrate the security utility of its executable safety properties through the discovery of PLC safety violations.
\end{itemize}

\section{Background}\label{sec:background}

PLC behavior depends on two interacting layers:  
\textbf{(i) Program layer} defines how inputs and stored state determine output commands.
We consider Structured Text (ST), standardized by IEC 61131-3~\cite{tiegelkamp2010iec}, which expresses control logic through assignments, control-flow constructs, and function or function-block calls.
Programs and function blocks may preserve state across invocations, making their behavior dependent on both current inputs and previous executions. 
\textbf{(ii) Hardware layer} encompasses the target PLC platform, its associated I/O modules, and their execution characteristics.
It characterizes three aspects:
(i) \emph{execution semantics}, including scan-cycle ordering, task scheduling, I/O updates, and timer and counter behavior;
(ii) \emph{hardware semantics}, including signal conversion, I/O response delays, and permissible operating ranges; and
(iii) \emph{platform compatibility}, including supported data types, numerical representations, conversion semantics, and addressing schemes.
The physical interpretation and permissible range of a program output depend on its associated hardware resources and deployment configuration.
Such constraints cannot necessarily be inferred from program logic or variable types alone.

\mypara{Cross-layer Safety Specification.} 
PLC safety specifications may depend on information from both the program and hardware layers.
At the program layer, assignments, control flow, and function-block calls determine how output values evolve under different inputs and program states.
At the hardware layer, operating limits, numerical representations, and execution semantics determine how these outputs are interpreted and whether they satisfy the applicable hardware constraints.
For example, an analog output value that is valid under one hardware configuration may exceed the permissible range of another due to differences in signal representation or operating limits.
Constructing applicable safety specifications therefore requires establishing semantic relationships between program entities and their corresponding hardware resources and constraints.

\mypara{Hardware-constrained Output Safety.}
We focus on hardware-constrained output safety, where a safety violation occurs when a PLC output exceeds its documented permissible operating range under the target deployment.
Let $P$ be a PLC program, $H$ its hardware profile, and $y_t$ an output value observed at execution step $t$.
An illustrative safety property is
$\mathbf{G}(L_H \leq g_H(y_t) \leq U_H)$,
where $L_H$ and $U_H$ denote the applicable operating bounds documented by the hardware manufacturer, $g_H$ maps the program output to its corresponding hardware command or physical quantity, accounting for scaling, units, and numerical representation, and $\mathbf{G}$ requires the condition to hold at every relevant output observation point.
The applicable bounds and mapping may vary across hardware, while input histories, program states, and execution timing may affect whether the property is violated.

We focus on output constraints that can be extracted from program semantics and hardware documentation.
Other safety requirements, such as whether activating a Boolean-controlled actuator is safe in a particular physical process, may require domain-specific knowledge and are beyond the scope of this work.

\mypara{Motivating Example.} 
Consider the program in Listing~\ref{lst:st_plc}, which increments an output command \texttt{Cmd} by an HMI-configurable parameter \texttt{Step} at each task invocation while \texttt{Enable} remains true.
Assume that an attacker can manipulate \texttt{Step} without modifying the trusted program, hardware configuration, or task scheduling parameters.

\begin{lstlisting}[
    caption={PLC controller with an HMI-configurable output increment.},
    label={lst:st_plc}]
FUNCTION_BLOCK OUTPUT_RAMP
    VAR_INPUT
        Enable : BOOL;
        Step : DINT;
    END_VAR
    VAR_OUTPUT
        Cmd : DINT := 0;
    END_VAR

    IF Enable THEN
        Cmd := Cmd + Step;
    ELSE
        Cmd := 0;
    END_IF;
END_FUNCTION_BLOCK
\end{lstlisting}

\begin{figure}[h]
\centering
\includegraphics[width=0.95\columnwidth]{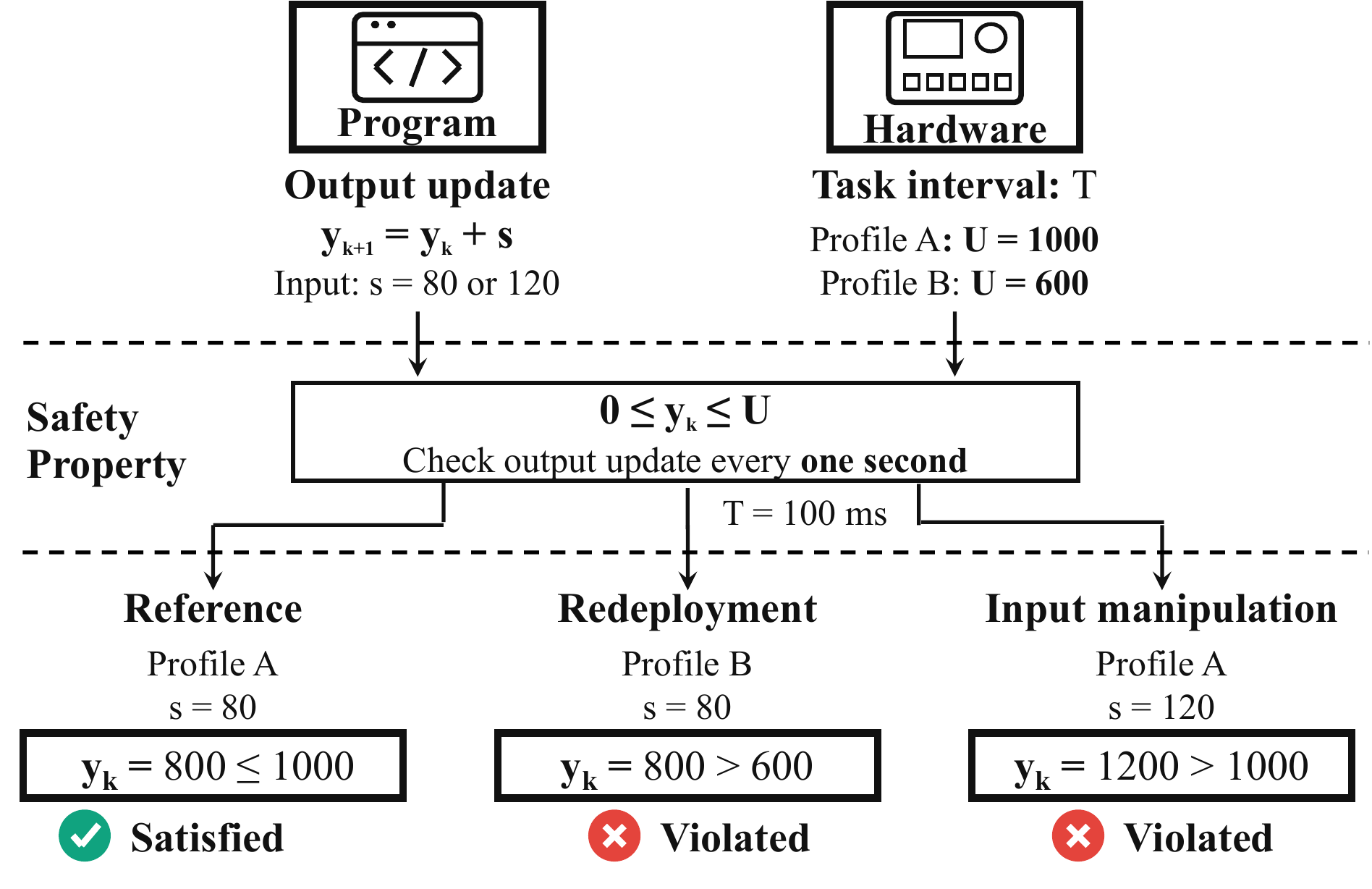}
\caption{Motivating example of hardware-constrained output safety.
Identical PLC program logic may produce compliant or noncompliant outputs under different hardware profiles, input values, and task intervals.}
\label{fig:motivating_example}
\end{figure}

Consider two hardware profiles, $H_A$ and $H_B$, with permissible output ranges of $[0,1000]$ and $[0,600]$, respectively.
As illustrated in Figure~\ref{fig:motivating_example}, with a task interval of 100 ms and $\texttt{Step}=80$, the program produces an output of 800 after ten invocations within one second.
This output satisfies the hardware constraint under $H_A$ but violates that under $H_B$, despite identical program logic and inputs.
Increasing the task interval to 200 ms reduces the number of invocations to five over the same duration, resulting in an output of 400 that satisfies both hardware constraints.
Furthermore, manipulating \texttt{Step} to 120 at the original task interval causes the output to reach 1200, violating the operating limit of $H_A$.

For an initially zero output, a constant increment $s$, and $n$ consecutive enabled invocations, the output is $ns$.
The corresponding hardware-constrained safety requirement is $L_H \leq ns \leq U_H$.
However, when inputs vary across invocations, the output depends on previous inputs and retained program state, while the number of invocations over a given duration depends on execution timing.

This example illustrates why safety specifications must account for both program semantics and hardware-specific constraints, and why their validation must consider varying inputs and execution conditions.

\section{Threat Model}
\label{sec:threat-models}

\sysname targets ST programs deployed across heterogeneous PLC platforms, where the same control logic must satisfy hardware-specific safety and operating constraints under varying execution and I/O semantics. 
We assume that the ST source is available and compatible with the \texttt{MATIEC} toolchain.

\begin{figure}[htb]
  \centering
  \includegraphics[width=\columnwidth]{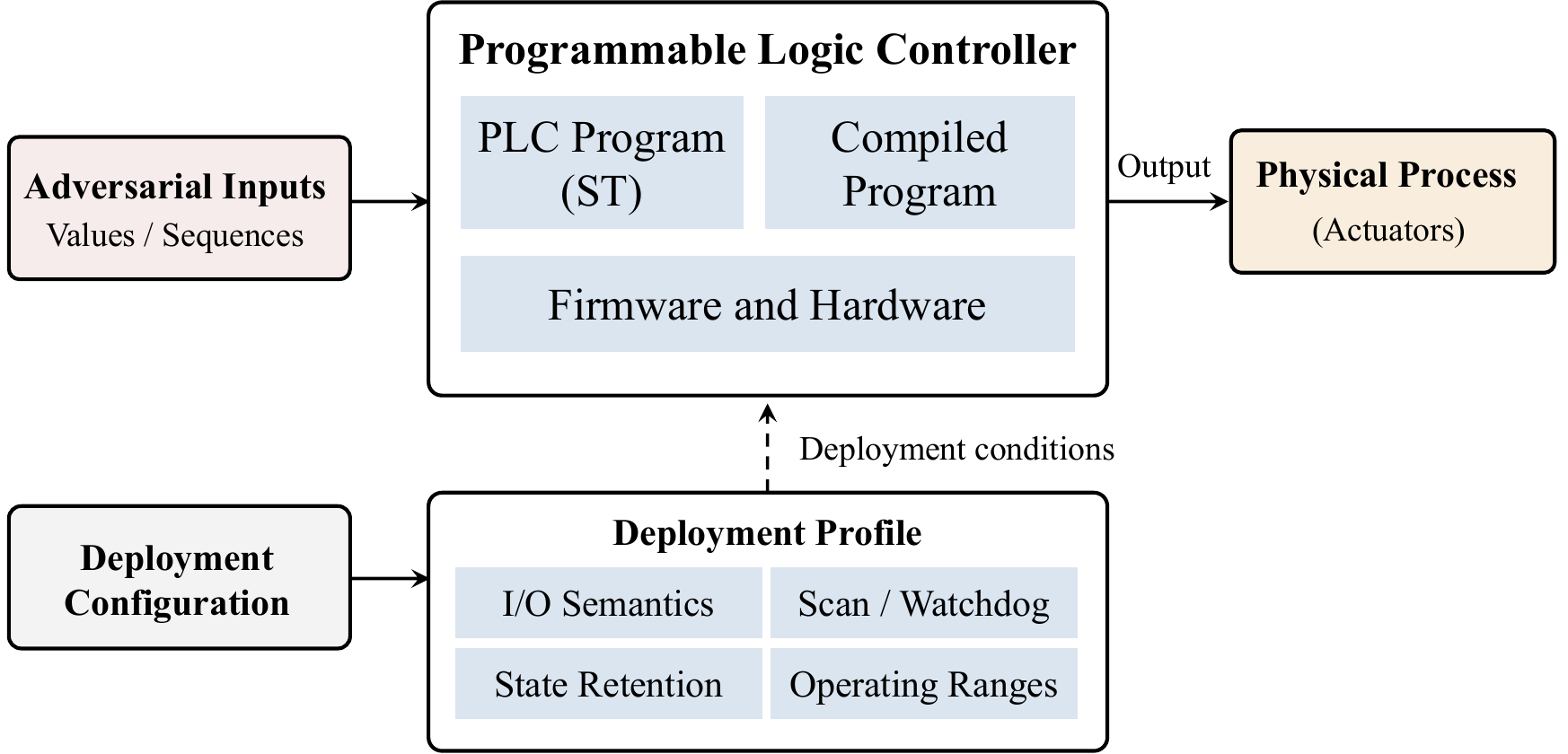}
  \caption{Threat model for \sysname. The adversary manipulates
PLC inputs, while deployment-specific execution semantics and
hardware constraints determine whether program behavior
violates applicable specifications.}
  \label{fig:threat_model}
\end{figure}

\mypara{Deployment Model.}
We consider a deployment setting in which the same ST program may be
reused across PLC platforms differing in scan intervals, watchdog
thresholds, signal bounds, variable retention, and I/O mappings.
Each deployment is characterized by a runtime profile derived from
vendor manuals and deployment configurations. The ST source,
compiled binary, vendor manuals, PLC firmware, and underlying hardware are trusted and cannot be modified by
the adversary. Figure~\ref{fig:threat_model} illustrates the trust
boundary and adversary capabilities.

\mypara{Adversary Model.} The adversary interacts with the running PLC exclusively through its input channels (e.g. analog sensor values, digital inputs, and multi-cycle input sequences).
The adversary may manipulate input values and their sequences within the admissible input domain to exercise timers, state transitions, and other scan-dependent program behavior. This input-only capability is
consistent with prior ICS threat models~\cite{mitre_attack_ics,
urbina2016limiting, yoo2019control} and reflects field-level access in industrial deployments. 
The adversary's objective is to induce violations of hardware-specific
safety or operating constraints by manipulating input values or
sequences, or exploiting deployment-dependent program behavior.

\mypara{Attack and Fault Surface.}
We consider four \textit{potentially overlapping} scenarios:
(1) \emph{input-induced violations}, where unexpected or adversarial
inputs exercise program logic that produces unsafe or out-of-bounds
behavior;
(2) \emph{deployment-induced violations}, where differences in signal
representation, scaling, or operating bounds cause program outputs
permitted on one platform to violate the constraints of another;
(3) \emph{timing-dependent violations}, where violations manifest
only under particular execution timings or input histories due to
differences in scan-cycle timing, watchdog enforcement~\cite{niedermaier2018you,
sehr2020programmable}, or input filtering; and
(4) \emph{combined violations}, where input manipulation triggers
violations only under specific hardware or execution configurations.
For example, differences in variable initialization and retention
across platforms~\cite{tiegelkamp2010iec} may cause the same input
sequence following a restart to lead to different control states,
one of which violates a documented constraint.

\mypara{Protection Goal and Scope.}
\sysname aims to generate hardware-aware specifications and identify
reachable program behaviors that violate them under a given deployment
profile. The objective is to expose violations arising from program
logic, deployment incompatibilities, adversarial inputs, or their
interactions before operational deployment. 
Compromise of the development toolchain, PLC firmware, controller
hardware, or the controller's power and network infrastructure~\cite{basnight2013firmware, biham2019rogue7,
castellanos2021attkfinder, kellerer2025attacks, yang2018detecting}
is out of scope.

\section{Design and Implementation}\label{sec:design}

\begin{figure*}[!t]
\centering
\includegraphics[width=\textwidth]{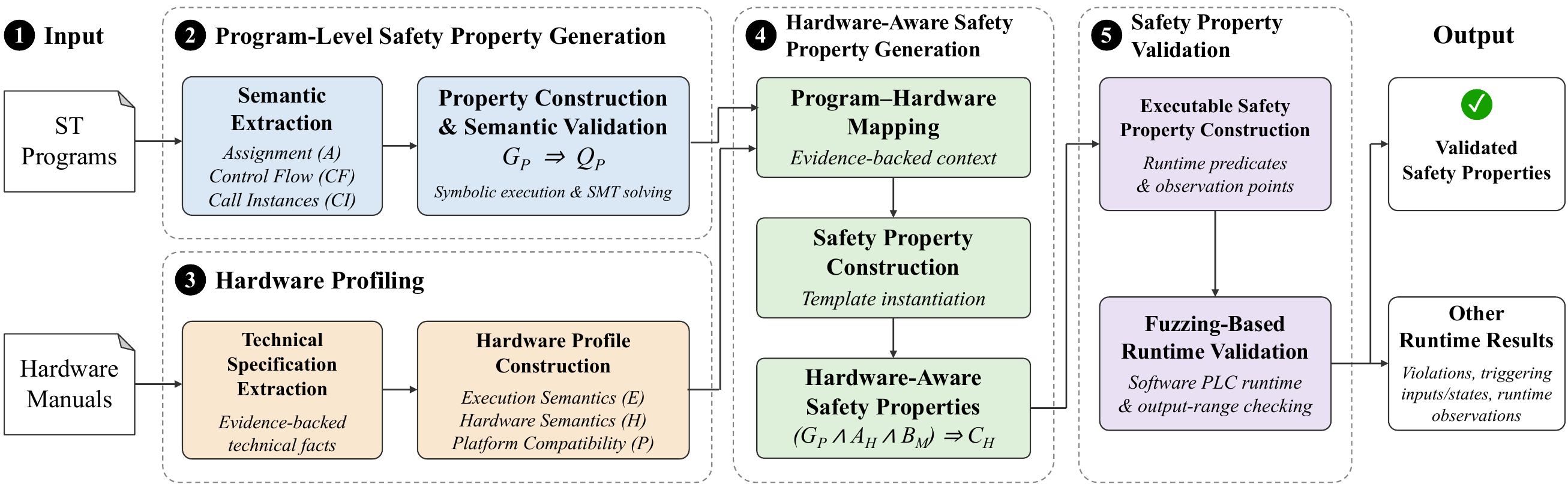}
\caption{Architecture of \sysname. \sysname 
takes ST programs and PLC hardware manuals, and outputs validated safety properties and the vulnerabilities identified by their violations.
}
\label{fig:arch}
\end{figure*}

Figure~\ref{fig:arch} illustrates the overall design of \sysname, which consists of five steps.
\textbf{\circled{1} Input.} \sysname takes as input an ST program and vendor documentation describing the target PLC and its associated hardware modules.
The same ST program can be evaluated under different hardware configurations without modifying its control logic.
\textbf{\circled{2} Program-level Safety Property Generation.} \sysname analyzes the ST program to extract three types of semantic properties: assignments, control flow, and call instances.
From these semantic properties, \sysname deterministically derives program-level safety properties and checks their consistency against symbolic execution and SMT solving (Section~\ref{ssec:prog_analysis}).
These properties characterize program behavior independently of the underlying hardware.
\textbf{\circled{3} Hardware Profiling.} In parallel with program analysis, \sysname constructs hardware profiles that characterize execution semantics, hardware semantics, and platform compatibility.
Hardware information is extracted from vendor documentation through static search, LLM-assisted analysis and manually validated.
The resulting profiles are reusable across PLC programs targeting compatible hardware configurations (Section~\ref{ssec:hw_analysis}). 
\textbf{\circled{4} Hardware-Aware Safety Property Generation.} \sysname instantiates semantic mapping templates between program entities and hardware properties to identify applicable hardware constraints.
Rather than replacing the original program-level safety properties, \sysname augments them with conditional safety constraints that connect program effects to hardware behavior, while preserving the supporting hardware evidence.
Unresolved mappings and missing evidence are explicitly recorded to avoid introducing unsupported safety assumptions.
This design enables the generation of deployment-specific safety properties for the same program across different hardware configurations (Section~\ref{ssec:prog_hw_mapping}). 
\textbf{\circled{5} Safety Property Validation.} \sysname translates the generated hardware-aware safety properties into executable predicates that evaluate the applicable program 
and hardware conditions and check the corresponding output
constraints.
It subsequently employs fuzzing to exercise program behaviors
within a software-based PLC runtime, using the executable
safety properties as test oracles to determine whether runtime
output values remain within their permitted sets
(Section~\ref{ssec:spec_validation}).

\subsection{Program-Level Safety Property Generation} \label{ssec:prog_analysis}
\sysname generates program-level safety properties (PS) in two steps: semantic extraction and property construction. Because our threat model treats an output value outside its permitted range as unsafe, we focus on program constructs that can directly determine an output value.

\subsubsection{Program Semantic Extraction} 
The extractor identifies three mutually exclusive semantic families that can directly produce an output effect.
\emph{Assignment (A)} family contains explicit assignments to an interface output that occur without a branch condition.
\emph{Control Flow (CF)} family contains output assignments governed by conditions such as \texttt{IF}, \texttt{ELSIF}, \texttt{ELSE}, or \texttt{CASE}. Our extractor records the complete effective guard, including enclosing branches and the exclusion of earlier alternatives.
\emph{Call Instances (CI)} family contains resolved function-block invocations whose \texttt{VAR\_OUTPUT} or \texttt{IN\_OUT} parameter is directly bound to an interface output. 
These families capture sufficient evidence to construct safety properties: what value is assigned, under what condition, and whether the value is produced by a called component.

\subsubsection{Safety Property Generation} 

Our safety-property construction is based on Hoare-style guarded postconditions, validated through symbolic execution and SMT solving. A guarded postcondition states that if a guard holds before a program statement is executed, a specified output condition must hold afterward. 
For example, for \texttt{Y := X + 1}, the guard is always true, and the postcondition requires \texttt{Y} to equal the value of \texttt{X + 1} evaluated at the source program point. For the guarded assignment \texttt{IF Temperature > 100 THEN Valve := FALSE}, the postcondition requires \texttt{Valve} to be false whenever the guard holds. For \texttt{TripFB(Q => Alarm)}, the resolved function-block behavior and output binding determine the value that \texttt{Alarm} must have after the invocation.

Each program-level safety property is represented as a guarded implication:
\begin{equation}
    \varphi_P := G_P \Rightarrow Q_P,
    \label{eq:program_property}
\end{equation}
where $G_P$ represents the effective guard evaluated at the originating source location, and $Q_P$ constrains the output value at the end of the invocation.
For an unguarded assignment, $G_P$ is set to $\mathit{true}$.
\sysname employs deterministic derivation rules to construct these properties based on their origin families.
Each generated property records its origin family, referenced variables and their types, guard, output constraint, observation points, and supporting semantic properties.
Listing~\ref{lst:prog_safety} presents a representative control-flow-derived safety property.

\begin{lstlisting}[style=jsonstyle,
caption={A simplified program-level safety property.},
label={lst:prog_safety}]
{
  origin_family: "control_flow",
  guard: "ABS(D) >= RES",
  postcondition: "Q = TRUE",
  scope: "one PLC invocation",
  validation: "symbolically validated"
}
\end{lstlisting}

\subsubsection{Semantic Validation}
\sysname applies symbolic execution to check each generated property against the modeled program transition. This prevents a local assignment from being accepted as a safety property when a later statement can overwrite its output effect. 
It constructs a symbolic program model $M_P$ from the typed executable intermediate representation (IR).
Using an SMT solver, \sysname checks whether $M_P \land G_P \land \neg Q_P$ is satisfiable.
A property is retained if no counterexample exists within the modeled execution scope of one invocation over typed input and entry-state values. 
Properties involving unsupported constructs (e.g., multidimensional or variably bounded arrays, recursive calls, and unmodeled functions) or inconclusive solver results are marked as unchecked hypotheses and excluded from subsequent stages.

Program-level safety properties serve as guarded assertions over PLC output transitions. Each property specifies an output condition that must hold after a scan when its program guard is satisfied. Because a violation constitutes an observable bad transition within a finite execution, these assertions are formal safety properties. Subsequent stages combine them with hardware and deployment constraints to generate hardware-aware safety properties.

\subsection{Hardware Profiling} \label{ssec:hw_analysis}

Hardware profiling captures the platform behavior needed to interpret a program-level output on a particular PLC deployment. 
It converts manual-derived technical facts into configuration-specific semantic properties describing the PLC hardware’s execution behavior, physical I/O behavior, and data representation. These properties provide the hardware assumptions and constraints used in subsequent property integration.

\subsubsection{Technical Specification Extraction}

Vendor hardware specifications are often distributed across PDF documents containing unstructured text, tables, and configuration-dependent statements. 
\sysname extracts structured facts from PLC and I/O-module manuals with static search and LLM assistance.
Each fact contains the relevant component, documented characteristic, applicability conditions, relation, value, and unit. It also retains the source document, page, and supporting text so that the extracted fact can be traced to its evidence. 
Extracted values, units, and applicability conditions are checked against their supporting documentation before being incorporated into hardware profiles. 

\subsubsection{Hardware Profile Construction} 

For a target PLC deployment, \sysname selects the applicable technical facts and normalizes them into hardware-profile constraints. The constraints are divided into execution semantics (\texttt{E}), hardware semantics (\texttt{H}), and platform compatibility (\texttt{P}). Execution semantics describe how program-computed values are transferred to physical outputs, such as writing the process-image outputs at each scan cycle. Hardware semantics characterize the operating limits of the selected I/O channel, including supported voltage or current ranges and response bounds. Platform compatibility specifies how values are represented, such as the width and signed range of an \texttt{INT}. As illustrated in Listing~\ref{lst:hw_profile_property}, these constraints jointly determine when an output becomes externally visible, whether its value can be represented correctly, and whether it falls within the operating range of the selected hardware. Under our threat model, hardware and platform constraints directly define output-value boundaries, while execution constraints establish the connection between the program output and the corresponding physical output. Each constraint is recorded with its applicability conditions and manual evidence for later property integration.

\begin{lstlisting}[style=jsonstyle,
caption={Representative hardware-profile semantic properties.}, 
label={lst:hw_profile_property}]
  {
    category: "E",
    component: "CPU 1510SP-1 PN",
    applies_when: "RUN mode with automatic cyclic I/O",
    constraint: "output transfer occurs every program cycle"
  },
  {
    category: "H",
    component: "1756-OB16E",
    applies_when: "falling output transition",
    constraint: "output delay <= 1000 us"
  },
  {
    category: "P",
    component: "ControlLogix CPU",
    applies_when: "BOOL values",
    constraint: "representation width = 1 bit"
  }
\end{lstlisting}

\subsection{Hardware-Aware Safety Property Generation} \label{ssec:prog_hw_mapping} 
Hardware profile properties describe hardware characteristics and constraints but do not directly identify the program entities to which they apply.
For example, a numerical output limit applies to a program variable only if the variable is mapped to the corresponding hardware channel and its numerical representation is compatible with the channel configuration.
Applying hardware constraints without resolving these relationships may result in incorrect or irrelevant safety properties.
\sysname bridges this gap in two steps: program-hardware mapping, and hardware-aware property generation.

\subsubsection{Program-Hardware Mapping}
\sysname introduces six mapping categories to resolve program-hardware bindings:
\emph{(1) Resource mapping} associates program inputs and outputs with physical I/O channels and modules;
\emph{(2) Representation mapping} associates program data types, numerical operations, and conversions with platform-specific representations;
\emph{(3) Execution mapping} associates program invocations and tasks with hardware execution semantics;
\emph{(4) Function-block mapping} associates function-block instances with their corresponding runtime semantics;
\emph{(5) State mapping} associates persistent program states with memory retention and initialization behavior; and
\emph{(6) Event and fault mapping} associates hardware events and faults with affected program entities. 
Based on these categories, we develop mapping templates, each specifying its applicability conditions, required bindings, relevant profile constraints, and the form of the resulting conditional safety constraint. \sysname applies these templates to construct an \textbf{evidence-backed context} containing the program guard, deployment binding, hardware conditions, and source evidence. This context prevents unrelated hardware facts from being combined with a program property and enables deployment-specific safety-constraint generation and cross-hardware adaptation.

\subsubsection{Safety Property Construction}

The design principle is to combine a program-level safety property with a hardware-profile constraint only when the mapping context shows that they concern the same output, deployment resource, and operating conditions. Ambiguous or unsupported mappings do not produce a safety constraint. Following this principle, \sysname instantiates an applicable template using the program guard, output postcondition, deployment binding, and hardware-profile constraints. The resulting property has the conditional form
\[
(G_P \land A_H \land B_M) \Rightarrow C_H,
\]
where \(G_P\) is the program guard, \(A_H\) captures the hardware applicability conditions, \(B_M\) contains the mapping preconditions, and \(C_H\) is the resulting hardware safety constraint. This output is a deployment-specific, hardware-aware safety property represented as a conditional safety constraint. 

For example, deploying a program that sets \texttt{Valve := FALSE} when \texttt{Temperature > 100} on an Allen-Bradley ControlLogix \texttt{1756-OB16E} module, with \texttt{Valve} bound to channel \texttt{DO0} under normal polarity, produces the following hardware-aware safety property:
\[
\begin{aligned}
&(\texttt{Temperature}>100 \land \text{normal polarity}\\
&\quad \land \texttt{Valve}\mapsto\texttt{1756-OB16E.DO0})\\
&\quad \Rightarrow \texttt{DO0}=\mathrm{OFF}.
\end{aligned}
\]
Here, the permitted physical output set is \(\{\mathrm{OFF}\}\), and observing \texttt{DO0} as ON violates the generated safety property.
Its satisfaction depends on subsequent execution and validation.

\subsection{Safety Property Validation}
\label{ssec:spec_validation}

The hardware-aware safety properties generated in Section~4.3
specify the permitted output values under particular program and
hardware conditions. To assess whether runtime output values
satisfy these constraints, \sysname translates the generated
properties into executable safety properties and evaluates them
through fuzzing-based runtime validation.

\subsubsection{Executable Safety Property Construction}
\sysname translates each conditional safety constraint into an
executable predicate by resolving its referenced variables,
deployment bindings, and observation points within the software
runtime. The predicate evaluates the program guard at its
originating source location and checks the hardware applicability
conditions and mapping preconditions. When these conditions hold,
it checks whether the runtime output satisfies
$o \in \mathcal{R}_H$, 
where $o$ is the output value at the specified observation point
and $\mathcal{R}_H$ is the permitted output set defined by the
hardware-aware safety constraint $C_H$. Properties whose required
conditions or output values cannot be evaluated within the
software runtime are marked as non-executable.

\subsubsection{Fuzzing-Based Runtime Validation}
\sysname employs fuzzing to exercise program behaviors under
diverse input and state conditions. The fuzzer generates typed
inputs and executes the program in a software-based PLC runtime
incorporating the applicable hardware semantics. During each
execution, \sysname evaluates the executable safety properties
at their specified observation points. The executable properties
serve as test oracles, determining whether the runtime output
values remain within their permitted sets under the applicable
program and hardware conditions.

\subsection{Implementation Details}

\sysname is primarily implemented in Python.
For program analysis, we employ a Tree-sitter IEC 61131-3 ST
parser and construct a typed executable IR
from the syntax tree using Python data classes.
We implement a custom symbolic execution engine that models
IEC 61131-3 semantics and uses Z3 as its reasoning backend
for semantic validation.

For hardware profiling, we use \texttt{pypdfium2} for native
text extraction and page rendering, and \texttt{pdfplumber}
for layout and table extraction.
Static extraction employs regular expressions, keyword
anchors, and table geometry, complemented by a configurable
LLM locally served through vLLM.
Program-level safety properties, hardware profiles, and
hardware-aware safety properties are represented in
structured JSON.
We implement 11 manually designed mapping template types,
which are deterministically applied for hardware-aware
safety property generation.

For safety property validation, \sysname translates
hardware-aware safety properties into executable C assertions
without LLM assistance.
The assertions are instrumented into the C code generated
by MATIEC, and hardware-specific semantics are incorporated through a software modeling layer.
We employ MATIEC for program compilation
and runtime execution, respectively, and integrate AFL++
with a custom harness and mutation strategies to support
typed PLC inputs.
The generated assertions serve as test oracles during
fuzzing and replay to check whether runtime output values remain
within their permitted sets.

\section{Evaluation}\label{sec:eval}

We evaluate \sysname across PLC hardware models to assess its effectiveness in hardware-aware safety specification generation and validation.
Our evaluation addresses three research questions:
\textbf{RQ1 (Effectiveness)}: How effectively \sysname generates accurate and comprehensive safety specifications compared with existing approaches;
\textbf{RQ2 (Design Choices)}: How individual design components, hardware configurations, and underlying LLMs affect specification generation effectiveness; and
\textbf{RQ3 (Security Utility)}: How effectively the generated executable safety properties enable the discovery of PLC safety violations under varying inputs and deployment conditions.
We first describe our experimental setup, followed by the evaluation results for each research question.

\subsection{Experimental Setup}\label{sec:eval:setup}

\mypara{PLC Programs.} We collect 190 ST programs from public sources~\cite{achamyeleh2025bridging,oscat_library}, covering diverse industrial control applications, including tank level and mixing control, conveyor and sorting systems, pump and valve control.
These programs exhibit varying levels of complexity in program size, control-flow structures, function and function-block calls, and stateful behavior.
We exclude programs that cannot be parsed and compiled by the MATIEC - IEC 61131-3 compiler~\cite{matiec}.

\mypara{Hardware Profiles.}
We construct hardware profiles for 14 PLC models from five manufacturers, covering diverse hardware architectures and associated I/O modules.
For each PLC model, we collect vendor documentation and extract information on execution semantics, hardware semantics, and platform compatibility through LLM-assisted analysis and manual validation.
One PLC model may be associated with multiple hardware profiles depending on its configured modules and operating conditions.
The resulting profiles are reusable across PLC programs targeting compatible hardware configurations.

\mypara{Ground Truth.} We build reference safety properties by examining PLC program semantics and the applicable hardware constraints documented in vendor manuals.
For each reference property, we validate the associated program variables, permissible operating ranges, numerical representations, and applicability conditions.
These reference properties serve as the ground truth for evaluating both specification generation and runtime safety violation detection.

\mypara{Baselines.} We consider three published approaches for comparison: AutoSpec~\cite{wen2024enchanting}, an LLM-based specification generation framework; SAIN~\cite{abbas2024sain}, which derives state-aware invariants through program analysis and execution traces; and ICSQuartz~\cite{villaicsquartz}, a scan-cycle-aware PLC fuzzing framework.
We additionally use AFL++ to assess the effectiveness of \sysname's fuzzing optimizations.
We describe the specific adaptations and configurations of these baselines in the corresponding RQs.

\mypara{Experimental Environment.} We use Qwen3.8-27B (served locally with vLLM)~\cite{qwen38hf} as the default underlying LLM for safety property generation unless otherwise specified.
For runtime safety validation, \sysname uses the MATIEC IEC 61131-3 compiler to execute ST programs and AFL++ 4.00c as its underlying fuzzing engine.
All experiments are conducted on a server with an AMD 32-core CPU, 500 GB of RAM, and three NVIDIA A100 80GB GPUs, running Ubuntu 22.04.4 LTS.

\subsection{RQ1: Safety Specification Generation Effectiveness}
\label{sec:eval:rq1}

We evaluate \sysname on the effectiveness of generating hardware-aware safety specifications, and compare it with AutoSpec, a hardware-aware adaptation of AutoSpec (AutoSpec-HW), and SAIN. %

\mypara{Baseline Adaptation.} 
Because these approaches are not specifically designed for hardware-aware PLC safety specification generation, we adapt them to our evaluation task while preserving their original methodologies.
For \emph{AutoSpec and AutoSpec-HW}, we adapt AutoSpec to support PLC programs written in ST while preserving its original specification generation and refinement strategies.
AutoSpec generates safety properties based on program information, and AutoSpec-HW additionally incorporates the validated hardware profiles into its generation context.
AutoSpec-HW receives the same hardware profiles and uses the same underlying LLM as \sysname, allowing us to evaluate the effectiveness of our design beyond the benefit of providing additional hardware knowledge.
For \emph{SAIN}, we collect representative normal execution traces for the evaluated PLC programs and apply SAIN's state-aware invariant generation approach.
We extract the resulting invariants concerning program output variables while preserving their state-dependent applicability conditions.
Unlike AutoSpec-HW, we do not incorporate hardware profiles into SAIN, because doing so would substantially alter its original behavior-based invariant generation methodology.

\mypara{Evaluation Scope and Metrics.} For each PLC hardware model, we select applicable programs based on their compatibility with the target hardware and associated modules.
We report the number of applicable programs (\textbf{\# Prog.}) and reference safety properties (\textbf{\# Ref. Prop.}) for each PLC model.
All approaches are evaluated on the same applicable programs and against the same set of reference safety properties (except for AutoSpec, which does not consider hardware-specific constraints).
We measure specification generation effectiveness using three metrics: \textbf{Coverage (Cov.)} measures the breadth of specification generation, calculated as the percentage of relevant output variables addressed by at least one generated safety property; \textbf{Precision (Prec.)} measures the correctness of specification generation, calculated as the percentage of generated safety properties that are semantically correct with respect to the reference properties; \textbf{Recall (Rec.)} measures the completeness of specification generation, calculated as the percentage of reference safety properties correctly recovered by the evaluated approach.

To ensure consistent comparison, we normalize the generated properties and remove semantically equivalent duplicates.
Property correctness is determined based on the program variables, permissible operating ranges, numerical representations, and conditions, rather than syntactic similarity.
We report per-model results and macro-average the three effectiveness metrics across the 14 PLC hardware models.

\begin{table*}[t]
\centering
\caption{Safety specification generation effectiveness across 14 PLC models.}
\label{tab:spec_generation}
\resizebox{\textwidth}{!}{
\begin{tabular}{@{}lrr*{12}{r}@{}}
\toprule
\multirow{2}{*}{\textbf{PLC Model}}
& \multirow{2}{*}{\begin{tabular}{@{}c@{}} \textbf{\#} \\ \textbf{Prog.} \end{tabular}}
& \multirow{2}{*}{\begin{tabular}{@{}c@{}} \textbf{\# Ref.} \\ \textbf{Prop.} \end{tabular}}
& \multicolumn{3}{c}{\textbf{AutoSpec}}
& \multicolumn{3}{c}{\textbf{AutoSpec-HW}}
& \multicolumn{3}{c}{\textbf{SAIN}}
& \multicolumn{3}{c}{\textbf{\sysname}} \\
\cmidrule(lr){4-6}\cmidrule(lr){7-9}\cmidrule(lr){10-12}\cmidrule(lr){13-15}
& &
& \begin{tabular}{@{}c@{}} Cov. \\ (\%) \end{tabular}
& \begin{tabular}{@{}c@{}} Prec. \\ (\%) \end{tabular}
& \begin{tabular}{@{}c@{}} Rec. \\ (\%) \end{tabular}
& \begin{tabular}{@{}c@{}} Cov. \\ (\%) \end{tabular}
& \begin{tabular}{@{}c@{}} Prec. \\ (\%) \end{tabular}
& \begin{tabular}{@{}c@{}} Rec. \\ (\%) \end{tabular}
& \begin{tabular}{@{}c@{}} Cov. \\ (\%) \end{tabular}
& \begin{tabular}{@{}c@{}} Prec. \\ (\%) \end{tabular}
& \begin{tabular}{@{}c@{}} Rec. \\ (\%) \end{tabular}
& \begin{tabular}{@{}c@{}} Cov. \\ (\%) \end{tabular}
& \begin{tabular}{@{}c@{}} Prec. \\ (\%) \end{tabular}
& \begin{tabular}{@{}c@{}} Rec. \\ (\%) \end{tabular} \\
\midrule
CompactLogix 5370 & 69 & 70 & 91.67 & 38.99 & 4.67 & 91.67 & 60.53 & 14.06 & 56.25 & 99.26 & 40.62 & \textbf{100} & \textbf{100} & \textbf{80.00} \\
ControlLogix 5561 & 69 & 70 & 91.67 & 38.99 & 4.67 & 91.67 & 60.53 & 14.06 & 56.25 & 99.26 & 40.62 & \textbf{100} & \textbf{100} & \textbf{80.00} \\
ControlLogix 5571 & 69 & 70 & 91.67 & 38.99 & 4.67 & 91.67 & 60.53 & 14.06 & 56.25 & 99.26 & 40.62 & \textbf{100} & \textbf{100} & \textbf{80.00} \\
ControlLogix 5000 & 69 & 70 & 91.67 & 38.99 & 4.67 & 91.67 & 60.53 & 14.06 & 56.25 & 99.26 & 40.62 & \textbf{100} & \textbf{100} & \textbf{80.00} \\
MicroLogix 1400 & 43 & 53 & \textbf{100} & 41.50 & 5.07 & \textbf{100} & 58.31 & 17.31 & 72.22 & \textbf{99.25} & 48.08 & 97.30 & 99.08 & \textbf{81.13} \\
Modicon M221 & 43 & 53 & \textbf{100} & 41.50 & 5.07 & \textbf{100} & 58.31 & 17.31 & 72.22 & \textbf{99.25} & 48.08 & 86.49 & 95.85 & \textbf{81.13} \\
Omron CJ1M & 51 & 62 & \textbf{90} & 35.77 & 3.78 & \textbf{90} & 53.39 & 16.07 & 65 & \textbf{99.25} & 44.64 & 73.91 & 86.25 & \textbf{83.87} \\
Omron CP2E & 51 & 62 & \textbf{90} & 35.77 & 3.78 & \textbf{90} & 53.39 & 16.07 & 65 & \textbf{99.25} & 44.64 & 86.96 & 89.35 & \textbf{83.87} \\
Siemens ET200SP & 69 & 70 & 91.67 & 38.99 & 4.67 & 91.67 & 60.53 & 14.06 & 56.25 & 99.26 & 40.62 & \textbf{100} & \textbf{100} & \textbf{80.00} \\
Siemens S7-1200 & 61 & 59 & \textbf{100} & 42.47 & 6.07 & \textbf{100} & 59.11 & 15.52 & 64.29 & \textbf{99.26} & 44.83 & 93.02 & 97.17 & \textbf{79.66} \\
Siemens S7-1500 & 24 & 28 & \textbf{100} & 42.79 & 2.75 & \textbf{100} & 55.47 & 33.33 & 52.94 & \textbf{100} & 29.63 & 88.89 & 82.57 & \textbf{92.86} \\
Siemens S7-300 & 69 & 70 & 91.67 & 38.99 & 4.67 & 91.67 & 60.53 & 14.06 & 56.25 & 99.26 & 40.62 & \textbf{100} & \textbf{100} & \textbf{80.00} \\
Wago 750-881 & 43 & 53 & \textbf{100} & 41.50 & 5.07 & \textbf{100} & 58.31 & 17.31 & 72.22 & 99.25 & 48.08 & \textbf{100} & \textbf{100} & \textbf{81.13} \\
Wago PFC200 & 62 & 59 & \textbf{100} & 43.16 & 6.02 & \textbf{100} & 59.23 & 15.52 & 64.29 & 99.26 & 44.83 & \textbf{100} & \textbf{99.60} & \textbf{79.66} \\
\midrule
\textbf{Average} & 56.57 & 60.64 & \textbf{95.00} & 39.89 & 4.69 & \textbf{95.00} & 58.48 & 16.63 & 61.83 & \textbf{99.31} & 42.61 & 94.76 & 96.42 & \textbf{81.67} \\
\bottomrule
\end{tabular}}
\footnotesize{\textit{Note:} AutoSpec is evaluated against program-level reference
safety properties only, as it does not consider hardware-specific
constraints.}
\end{table*}

\mypara{Overall Effectiveness.} 
Table~\ref{tab:spec_generation} presents the safety specification generation results of \sysname and the three baselines across 14 PLC models, covering 792 applicable program--model pairs and 849 reference safety properties.
Overall, \sysname achieves an average coverage of 94.76\%, precision of 96.42\%, and recall of 81.67\%.
Compared with AutoSpec and AutoSpec-HW, \sysname achieves comparable coverage while substantially improving precision by 56.53 and 37.94 percentage points, and recall by 76.98 and 65.04 percentage points, respectively.
SAIN achieves the highest average precision (99.31\%) but considerably lower coverage (61.83\%) and recall (42.61\%).
Across all 14 PLC models, \sysname consistently achieves the highest recall, ranging from 79.66\% to 92.86\%, outperforming SAIN by 39.06 percentage points on average.
Furthermore, \sysname achieves 100\% coverage and precision on seven PLC models.

\mypara{Results Analysis.}
We observe identical specification generation results across several PLC models, including the four Rockwell Automation models (CompactLogix 5370 and ControlLogix 5561, 5571, and 5000), as well as Siemens ET200SP and S7-300.
This is because these models share similar hardware characteristics relevant to the evaluated ST programs, while their differences in output response delays (e.g., a maximum output delay of 50–500 µs for the embedded outputs of the CompactLogix 5370 versus 1 ms for the 1756-OB16E output module of the ControlLogix controllers) do not affect the applicable safety properties. 
However, these results do not imply that PLC programs can be safely migrated across these models in general, as other programs may depend on hardware characteristics that differ across deployments.

Despite consistently outperforming the baselines in recall, \sysname does not recover all reference safety properties, with recall ranging from 79.66\% to 92.86\%.
This is primarily attributed to its conservative property generation strategy, which requires safety properties to be explicitly bound to program postconditions.
When such bindings cannot be unambiguously established, \sysname refrains from generating the corresponding properties, sacrificing recall to avoid generating unsupported properties.
For example, a program closes an inlet valve in two separate branches, one when the system is switched off and another when the level error does not exceed its upper threshold. A reference property states that the valve is closed whenever either condition holds. \sysname generates one property for each branch, each bound to the effective guard of that branch, so neither property matches the combined condition.

SAIN achieves slightly higher average precision than \sysname (99.31\% vs. 96.42\%), but exhibits substantially lower coverage and recall.
SAIN derives state-aware invariants from program analysis and observed execution behavior, limiting the scope of generated properties to behaviors captured by its analysis and execution traces.
In contrast, \sysname considers additional hardware-specific constraints and their relationships with program entities, enabling it to recover a broader set of safety properties but introducing additional chances for incorrect property generation.
We examined the properties that reduce the precision of \sysname and found that these properties remained unmapped due to unresolved deployment bindings or missing hardware specifications.

Incorporating hardware profiles into AutoSpec improves its average precision and recall by 18.59 and 11.94 percentage points, respectively, while leaving coverage unchanged across all 14 PLC models.
This suggests that hardware knowledge improves the correctness and completeness of generated properties rather than expanding the set of output variables addressed by AutoSpec.
The identical coverage is due to AutoSpec-HW reusing AutoSpec's decomposition and output identification. Coverage counts every relevant output in a generated clause for both frameworks and the inclusion of hardware profiles does not affect the set of covered outputs.

Nevertheless, AutoSpec-HW still exhibits substantially lower precision and recall than \sysname, indicating that providing hardware knowledge alone is insufficient and highlighting the importance of explicitly mapping hardware constraints to program semantics.
Notably, AutoSpec achieves recall ranging from 2.75\% to 6.07\%. This indicates that covering relevant output variables does not necessarily lead to the recovery of reference safety properties.

\begin{takeaway}
\textbf{RQ1 Takeaway.}
\sysname achieves high coverage (94.76\%) and precision (96.42\%), while substantially outperforming all baselines in recall (81.67\%), demonstrating the effectiveness of hardware-aware safety specification generation.
\end{takeaway}

\subsection{RQ2: Impact of Design Choices}
\label{sec:eval:rq2}

\begin{figure}[!htb]
  \centering
  \includegraphics[width=\columnwidth]{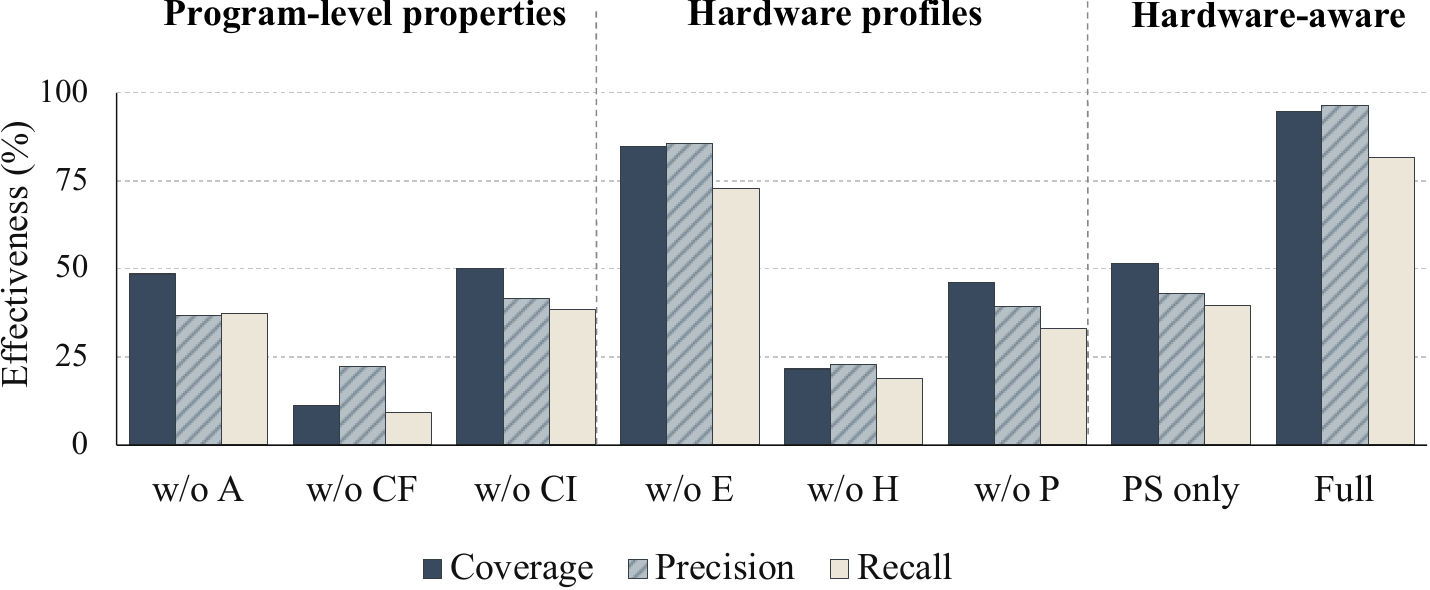}
  \caption{Impact of \sysname's design components on safety specification
generation effectiveness. A, CF, and CI denote assignment, control-flow,
and call-instance property families, respectively; E, H, and P denote
execution semantics, hardware semantics, and platform compatibility.
PS only excludes hardware-aware property generation.}
  \label{fig:ablation}
\end{figure}

\subsubsection{Impact of Design Components}
We conduct three ablation experiments to assess the contributions of individual design components to \sysname's specification generation effectiveness.
Specifically, we examine (i) the three families of program-level safety properties (A, CF, and CI), (ii) the three categories of hardware profile properties (E, H, and P), and (iii) the overall impact of hardware awareness by comparing program-level safety property generation (PS only) with Full \sysname.
For (i), we disable property generation for each origin family while retaining the underlying program semantics.
For (ii), we exclude each category of hardware profile properties while retaining the mapping mechanism.
We use the same applicable programs and evaluation metrics as in RQ1 and report the average results across the 14 PLC models in Figure~\ref{fig:ablation}.

\mypara{Results Analysis.}
\emph{Impact of Program-Level Safety Properties.}
As shown in Figure~\ref{fig:ablation}, disabling any of the three property origin families substantially reduces specification generation effectiveness.
Among them, CF has the largest impact: disabling CF reduces coverage, precision, and recall from 94.76\%, 96.42\%, and 81.67\% to 11.19\%, 22.43\%, and 9.33\%, respectively.
This suggests that a large portion of safety-relevant output effects in the evaluated ST programs originate from conditional assignments, where output constraints depend on their execution conditions.
Disabling A or CI also leads to substantial reductions, with recall dropping to 37.33\% and 38.46\%, respectively.
These results demonstrate that assignments, control flow, and call instances provide complementary information for safety property generation, and considering only a subset of these property families is insufficient to capture program behavior comprehensively.

\emph{Impact of Hardware Profiles.}
Among the three hardware profile categories, removing H causes the largest reduction in effectiveness, decreasing coverage, precision, and recall by 73.13, 73.72, and 62.66 percentage points, respectively.
This is because H provides operating limits and I/O characteristics that are directly relevant to hardware-constrained output safety.
Removing P also substantially reduces all three metrics, with precision dropping to 39.39\%, highlighting the importance of platform-specific numerical representations and conversion semantics in correctly interpreting program outputs.
In comparison, removing E has a relatively smaller impact, reducing coverage, precision, and recall by 9.88, 10.73, and 8.72 percentage points, respectively.
This suggests that while hardware operating limits and platform compatibility play more direct roles in generating output safety constraints, execution semantics provide complementary information about the conditions under which these constraints apply.

\emph{Impact of Hardware Awareness.}
As shown in Figure~\ref{fig:ablation}, incorporating hardware profiles through program--hardware mapping improves coverage from 51.69\% to 94.76\%, precision from 42.98\% to 96.42\%, and recall from 39.61\% to 81.67\%.
Although program-level safety properties characterize output behavior, they do not necessarily capture the operating constraints of the underlying hardware.
By mapping program entities to applicable hardware profile properties, \sysname can identify deployment-specific constraints that cannot be derived from program semantics alone.
The substantial improvements across all three metrics demonstrate the importance of jointly considering program semantics and hardware knowledge for accurate and comprehensive PLC safety specification generation.

\subsubsection{Impact of Hardware Deployment Configurations}

We evaluate whether \sysname can adapt safety specifications when an ST program is deployed across different hardware. A correct adaptation must update the affected hardware-dependent constraints. It must also preserve program-level safety properties and hardware constraints that remain valid. We compare \sysname with AutoSpec-HW. AutoSpec-HW receives the target hardware profile and regenerates the safety specification.

\mypara{Results Analysis.} Table~\ref{tab:hardware_adaptation} presents the results across four hardware transfers. \sysname correctly adapts 74.07\% of the hardware-dependent properties and preserves 92.47\% of the unaffected properties, compared with 25.93\% and 12.74\% for AutoSpec-HW, respectively. \sysname achieves 100\% adaptation accuracy across all property types and target deployments.

\sysname achieves adaptation recall of 100\% for numerical representation and 80\% for output range. Conditional output range recall is lower (57.89\%–63.64\%) as \sysname excludes conditional properties with unresolved program–hardware bindings. For preservation, \sysname retains all output range properties and achieves 96.58\%–96.92\% recall for numerical representation. AutoSpec-HW achieves only 2.31\%–2.56\% preservation recall for numerical representation because it omits program variable constraints. It also fails to correctly adapt any conditional output range properties.

These results show that providing hardware knowledge alone is insufficient for specification adaptation. By separating program-level properties from hardware-dependent constraints, \sysname updates affected properties while preserving those that remain valid.

\begin{table*}[t]
\centering
\caption{Safety specification adaptation across hardware deployments.}
\label{tab:hardware_adaptation}
\resizebox{\textwidth}{!}{%
\begin{tabular}{@{}llrcccccccc@{}}
\toprule
\multirow{3}{*}{\textbf{Source $\rightarrow$ Target}} &
\multirow{3}{*}{\textbf{Safety property type}} &
\multirow{3}{*}{\textbf{\# Prog.}} &
\multicolumn{4}{c}{\textbf{AutoSpec-HW}} &
\multicolumn{4}{c}{\textbf{SPECPLC}} \\
\cmidrule(lr){4-7} \cmidrule(lr){8-11}
& & &
\multicolumn{2}{c}{\textbf{Adaptation}} &
\multicolumn{2}{c}{\textbf{Preservation}} &
\multicolumn{2}{c}{\textbf{Adaptation}} &
\multicolumn{2}{c}{\textbf{Preservation}} \\
\cmidrule(lr){4-5} \cmidrule(lr){6-7}
\cmidrule(lr){8-9} \cmidrule(lr){10-11}
& & &
\textbf{Acc. (\%)} & \textbf{Rec. (\%) }& \textbf{Acc. (\%)} & \textbf{Rec. (\%)} &
\textbf{Acc. (\%) }& \textbf{Rec. (\%) }& \textbf{Acc. (\%)} & \textbf{Rec. (\%)} \\
\midrule

\multirow{3}{*}{\shortstack[l]{Wago 750-550 $\rightarrow$\\ Siemens S7-300}}
& Output range
& 6  & 66.67 & 40.00 & 57.14 & 50.00
     & 100.00 & 80.00 & 100.00 & 100.00 \\
& Numerical representation
& 35 & 100.00 & 75.00 & 100.00 & 2.31
     & 100.00 & 100.00 & 100.00 & 96.92 \\
& Conditional output range
& 6  & 0.00 & 0.00 & 55.56 & 46.88
     & 100.00 & 57.89 & 81.25 & 81.25 \\
\midrule

\multirow{3}{*}{\shortstack[l]{Wago 750-550 $\rightarrow$\\ Siemens S7-1200}}
& Output range
& 6  & 66.67 & 40.00 & 57.14 & 50.00
     & 100.00 & 80.00 & 100.00 & 100.00 \\
& Numerical representation
& 34 & 100.00 & 75.00 & 100.00 & 2.56
     & 100.00 & 100.00 & 100.00 & 96.58 \\
& Conditional output range
& 6  & 0.00 & 0.00 & 45.45 & 37.50
     & 100.00 & 63.64 & 83.33 & 75.00 \\
\midrule

\multirow{3}{*}{\shortstack[l]{Wago 750-550 $\rightarrow$\\ CompactLogix 5370}}
& Output range
& 6  & 80.00 & 40.00 & 57.14 & 50.00
     & 100.00 & 80.00 & 100.00 & 100.00 \\
& Numerical representation
& 35 & 100.00 & 75.00 & 100.00 & 2.31
     & 100.00 & 100.00 & 100.00 & 96.92 \\
& Conditional output range
& 6  & 0.00 & 0.00 & 48.39 & 37.50
     & 100.00 & 63.64 & 83.33 & 75.00 \\
\midrule

\multirow{3}{*}{\shortstack[l]{Wago 750-550 $\rightarrow$\\ Wago 750-562}}
& Output range
& 6  & 66.67 & 40.00 & 57.14 & 50.00
     & 100.00 & 80.00 & 100.00 & 100.00 \\
& Numerical representation
& 35 & 100.00 & 75.00 & 100.00 & 2.31
     & 100.00 & 100.00 & 100.00 & 96.92 \\
& Conditional output range
& 6  & 0.00 & 0.00 & 45.45 & 37.50
     & 100.00 & 63.64 & 83.33 & 75.00 \\
\bottomrule
\end{tabular}%
}
\end{table*}

\begin{takeaway}
\textbf{RQ2 Takeaway.} All property families and hardware categories contribute to \sysname's effectiveness, with control flow and hardware semantics having the greatest impact. Hardware awareness improves recall from 39.61\% to 81.67\%. Across deployments, \sysname correctly adapts 74.07\% of hardware-dependent properties and preserves 92.47\% of unaffected properties.
\end{takeaway}

\subsection{RQ3: Security Utility}
\label{sec:eval:rq3}

\subsubsection{Effectiveness of Executable Safety Properties}
We evaluate how often \sysname can execute its generated safety properties in the modeled PLC runtime and how accurately those properties detect reference violations. Table~\ref{tab:executable_sp} reports the percentage of executable properties, the numbers of tests and reference violations, and detection precision, recall, and F1 for each PLC configuration.

\mypara{Results Analysis.}
Across the 14 configurations, 88.38\% to 97.80\% of the generated properties were executable. Detection recall exceeded 92\% on every configuration, while precision varied from 52.91\% to 87.63\%. The Siemens S7-1500 illustrates why both measures matter. It had the highest proportion of executable properties (97.80\%) and detected reference violations with 95.73\% recall, yet its precision was the lowest (52.91\%). The Wago 750-881 achieved the highest F1 score (90.99\%), combining 83.51\% precision with 99.94\% recall. These results show that the generated checks detected a large share of reference violations across configurations, while the reliability of individual reported violation varied by PLC model.

\subsubsection{Safety Violation Discovery}

We compare \sysname with ICSQuartz~\cite{villaicsquartz} using its benchmark of 17 programs. These programs use a CODESYS-specific ST dialect that MATIEC does not support. We port the programs to standard ST while preserving their interfaces and adapting unsupported arithmetic, memory functions, and string operations. Using ICSQuartz's compiler, we confirm that both versions produce identical outputs for all inputs and do not trigger runtime errors. 

Both approaches fuzz the programs using a time budget of 300 seconds per program across five trials. We extend ICSQuartz with our emulated hardware runtime (ICSQuartz~+~HP) for hardware-specific comparison. We evaluate both approaches against the same reference safety properties.

We use five ST programs from our evaluation set (based on high branching factor). We deploy each program on all 14 PLC models. Each program is fuzzed for 300 seconds across five trials, and all detected violations are confirmed by replaying their triggering inputs.

\mypara{Discovery Effectiveness.}
\sysname detects 681 bug–PLC pairs, compared with 562 for ICSQuartz~+~HP and 640 for AFL++~+~HP. \sysname detects 21.17\% more pairs than ICSQuartz~+~HP. All violations detected by \sysname are reproduced through replay. \sysname also detects more bugs that require multiple scan cycles. \sysname detects 471 bug–PLC pairs, compared with 394 for ICSQuartz~+~HP and 466 for AFL++~+~HP. For single-scan bugs, \sysname detects 210 pairs, compared with 168 and 174 for the respective baselines.

\begin{figure}[!htb]
  \centering
  \includegraphics[width=0.84\columnwidth]{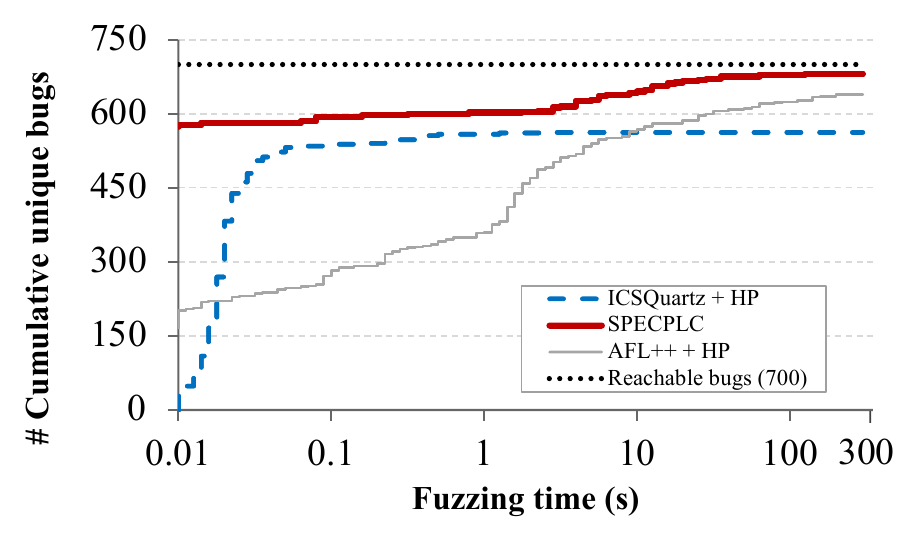}
  \caption{Cumulative bug discovery over time}
  \label{fig:bug_curve}
\end{figure}

\mypara{Discovery Efficiency.}
Figure~\ref{fig:bug_curve} shows the cumulative number of detected bug–PLC pairs over time. \sysname detects its first violation within 0.01 seconds on all PLC models, compared with 0.02–0.12 seconds for ICSQuartz~+~HP. \sysname detects 574 pairs at the first recorded measurement, exceeding the final count of ICSQuartz~+~HP. ICSQuartz~+~HP detects 538 pairs within 0.1 seconds and stops discovering new pairs after 2.8 seconds. \sysname surpasses the final count of AFL++~+~HP (640) within 9 seconds and reaches 681 after 126 seconds. AFL++~+~HP requires 200 seconds to reach 640 pairs. These results demonstrate the effectiveness of \sysname's targeted corpus construction and customized mutation.

\begin{figure}[!htb]
  \centering
  \includegraphics[width=0.8\columnwidth]{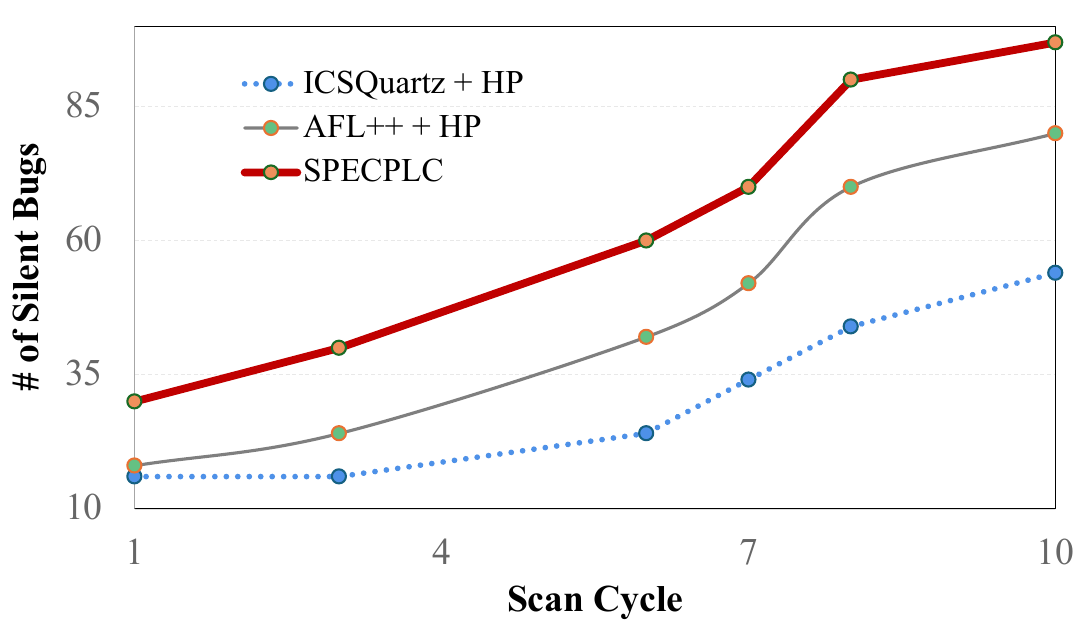}
  \caption{Cumulative silent bug detection over scan cycles}
  \label{fig:silent_bug_cycle}
\end{figure}

\mypara{Characterization of Discovered Safety Violations.}
We identify two characteristics of the discovered violations. First, deployment-dependent violations may not produce observable runtime errors on certain PLCs. \sysname detects 127 more bug–PLC pairs than ICSQuartz~+~HP on PLCs that silently continue execution after such violations. The same out-of-bounds access halts or raises a runtime error on some PLCs but goes unnoticed on PLCs that silently continue execution. Second, state-dependent violations require input sequences across multiple scan cycles. \sysname explores these sequences by preserving program state across scans.

Program-level safety properties also reveal how bugs affect program outputs. For example, a program increments a counter when the analog level rises above 20,000. The counter determines the bounds of a copy loop over a 100-element buffer. After the third rising edge, the loop reads beyond the buffer. On the Omron CJ1M, 142 of the 465 replayed inputs that trigger this bug also violate the program-level safety property that requires the outlet valve to remain open when the system is on. \sysname detects the bug through its safety properties, whereas ICSQuartz~+~HP misses it. 

\begin{takeaway}
\textbf{RQ3 Takeaway.} \sysname detects 681 bug–PLC pairs, 21.17\% more than ICSQuartz integrated with our hardware profiles. Its executable safety properties provide the largest gains on emulated PLC runtimes that neither halt nor report runtime errors. All detected violations are reproduced through replay.
\end{takeaway}
\section{Discussion and Limitations} \label{sec:discuss}
\textbf{Scope of Safety Properties.} \sysname focuses on program specific hardware-constrained output safety. A violation occurs when an output violates a program-level safety constraints or hardware-specific operating requirements. \sysname derives these properties from program semantics and vendor documentation without additional domain knowledge. Other safety requirements depend on knowledge of the controlled physical process. These include actuator safety, interlocks across devices, and process dynamics. Such requirements are beyond the scope of this work. \sysname uses execution timing and module response behavior to construct output safety properties rather than standalone safety requirements. Extending \sysname with process-level specifications remains future work.

\textbf{Dependence on Vendor Documentation.} The hardware-aware properties generated by \sysname are only as complete and accurate as the vendor documentation from which the hardware profiles are constructed. When required hardware information is missing, \sysname records the corresponding properties as unresolved or partially resolved rather than introducing unsupported assumptions. This design avoids incorrect properties. In our evaluation, most properties that reduce precision in RQ1 and the conditional properties missed during cross-hardware adaptation in RQ2 are caused by unresolved deployment bindings or missing hardware specifications. Constructing hardware profiles requires a one-time effort per hardware configuration, and the resulting profiles are reusable across all programs deployed on that configuration.

\textbf{Fidelity of the Software Runtime.} \sysname validates safety properties using a MATIEC-based software runtime. Each scan advances logical time according to the configured task interval. The runtime preserves program state and task scheduling. It also models documented hardware behavior, including runtime errors and output response limits. However, it does not capture precise physical timing, scan-time jitter, interrupt handling, communication delays, or analog I/O behavior. \sysname evaluates physical output constraints using terminal models derived from hardware profiles. It marks properties that cannot be evaluated in software as non-executable. Detected violations should therefore be confirmed on physical PLCs or hardware-in-the-loop (HIL) testbeds before deployment. Prior work explores real-time simulation~\cite{tychalas2020iffset}, timing models using UML statecharts~\cite{seidel2010modelling}, and virtual fuzzing with timing-accurate validation~\cite{niedermaier2018you}. Integrating these techniques could improve runtime fidelity while maintaining fuzzing throughput.

\textbf{Representativeness of the Evaluation.} We evaluate \sysname using 190 publicly available ST programs~\cite{achamyeleh2025bridging, oscat_library}. These programs may not represent the size and complexity of industrial control software. We exclude programs that MATIEC cannot compile. Vendor-specific ST programs, such as those in the ICSQuartz benchmark, require porting to standard ST. In RQ3, we evaluate violation in five programs across 14 PLC models. These bugs cover single-scan and multi-scan triggering conditions. However, they may not represent the full diversity of real-world PLC bugs.

\textbf{Generalization.} \sysname currently targets ST programs. Other IEC 61131-3 languages can be translated to ST~\cite{darvas2016generic}, potentially extending its applicability. The core design of \sysname is independent of the target domain. It derives program-level properties, extracts documented hardware constraints, and connects them through program–hardware mapping. This design could benefit other systems that deploy the same control logic across different hardware platforms.

\section{Related Work}\label{sec:related}

\subsection{Safety Verification and Testing}

Early work on PLC safety analysis started with execution-level modeling. TSV~\cite{mclaughlin2014trusted} introduced symbolic execution over scan-cycle logic to construct bounded temporal execution trees capturing PLC cyclic behavior for formal analysis. Building on this, later approaches adopt model checking as a verification foundation. Darvas et al.~\cite{darvas2019plcverif} translate IEC~61131-3 programs into formal representations as NuSMV models and timed automata enabling verification of temporal logic specifications over abstract program models. Further efforts refine the extraction of behavioral structure from PLC programs. VetPLC~\cite{zhang2019vetplc} derives timed event sequences from ST program to capture cross-device temporal dependencies in distributed control systems. SAIN~\cite{abbas2024sain} combines control and data flow analysis to derive state aware invariants for runtime monitoring, while PLC-Sleuth~\cite{yang2020plc} infers invariants from network traffic to support intrusion detection without requiring direct access to source code.
These approaches rely on externally provided properties or characterize observed program behavior. They do not check whether the behavior satisfies the documented operating constraints of the target hardware.

While traditional safety analysis isolates operational faults, recent work recognizes that malicious interventions in PLC logic can lead to physical safety violations extending analysis towards system-level and cross-layer reasoning. AttkFinder~\cite{castellanos2021attkfinder} applies information-flow analysis to identify potential attack vectors in PLC programs. Scaphy~\cite{ike2023scaphy} correlates SCADA and physical layer events to detect complex cyber-physical attacks. Dynamic analysis techniques also explore vulnerabilities through program execution. IFFSET~\cite{tychalas2020iffset} introduces in-field fuzzing through system emulation. ICSFuzz~\cite{tychalas2021icsfuzz} manipulates I/Os and repurposes binary code to enable instrumented fuzzing of ICS control applications.

Recent studies extend PLC fuzzing to stateful execution and instruction-level analysis. ICSQuartz~\cite{villaicsquartz} uses scan-cycle aware mutation to discover vulnerabilities. Cheng et al.~\cite{cheng2026llm} use dependency-aware seed generation, diverse instruction-invocation contexts and constrained parameter mutation. These approaches highlight the importance of preserving program state and execution context. However, they primarily detect crashes, runtime errors or differences between execution environments. They cannot determine deployment-specific safety requirements for PLC programs. \sysname complements these approaches by providing executable, hardware-aware safety properties as test oracles.

\subsection{Specification Inference and Generation}

Initial attempts at reducing dependency on manual specifications focus on trace-based inference. Xiong et al.~\cite{xiong2020user} derive behavioral properties from execution traces in industrial control systems. Ta'veren~\cite{dong2026discovering} reconstructs finite-state models from PLC binaries providing a more explicit behavioral representation. However, verification in both cases still depends on externally defined correctness policies.

Recently, large language models have been explored as an alternative mechanism for specification synthesis. SpecGen~\cite{ma2025specgen} shows that LLMs can generate formal program specifications through iterative refinement with verifier feedback. AutoSpec~\cite{wen2024enchanting} combines static analysis with LLM-based synthesis to generate specifications for decomposed program components and validates them with a program verifier. Within the PLC domain, LLM4PLC~\cite{fakih2024llm4plc} integrates LLMs with compilers and model checkers for code generation. Agents4PLC~\cite{liu2024agents4plcautomatingclosedloopplc} extends this with a multi-agent feedback loop. These works establish LLMs' potential in the PLC domain but target code generation rather than safety specification construction.

Existing methods either infer partial behavioral properties from execution artifacts, synthesize specifications that characterize the implemented program, or focus on program synthesis rather than specification construction. None of them relates the resulting properties to the documented constraints of the target hardware. Unlike LLM-driven specification generation approaches~\cite{ma2025specgen, wen2024enchanting}, \sysname derives program-level properties deterministically from ST semantics and checks their consistency with a symbolic model of program behavior, reducing unsupported or hallucinated safety assumptions; it uses an LLM only as a verified fallback when extracting hardware specifications from vendor manuals.
Hardware-specific constraints are incorporated separately through program--hardware mapping, allowing the same program-level properties to be reused across hardware deployments and adapted when a program is moved to different hardware.

\subsection{Hardware-Dependent PLC Semantics}

Previous studies on PLC semantics have focused on capturing execution behavior induced by scan-cycle control logic. K-ST~\cite{wang2023k} formalizes the operational semantics of IEC~61131-3 Structured Text, revealing that even standard-compliant implementations can exhibit behavioral differences across platforms. SePanner~\cite{meng2023sepanner} reconstructs variable-level
semantics from network observations. However, these approaches capture semantics under specific execution assumptions and do not model how such semantics shift across deployment contexts.

A range of studies in industrial control systems~\cite{giraldo2018survey, conti2021survey, lopez2024sok} show that execution behavior is strongly influenced by runtime configuration and hardware interfaces. This dependency is empirically reinforced by PLC-BEAD~\cite{achamyeleh2025bridging}, which reveals significant variation in compiled code across compilers and platforms. Benkraouda et al.~\cite{benkraouda2023towards} further show that PLC software compiled for different platforms differs in its binary structure and execution behavior. As a result, safety properties that hold in one deployment context may not remain valid under another.

These findings show that PLC programs exhibit target-hardware-dependent behavior. Existing approaches study program semantics and behavior but do not link them to documented hardware constraints. They also do not provide safety specifications that adapt to different hardware deployments.

\section{Conclusion} \label{sec:conclusion}

This paper presented \sysname, a framework for hardware-aware safety specification generation and validation of PLC programs. \sysname derives program-level safety properties from ST semantics and checks them against a symbolic program model. It constructs reusable hardware profiles from vendor documentation and maps them to program entities. It generates deployment-specific safety properties and uses them as executable oracles for scan-cycle-aware fuzzing.

We evaluated \sysname on 190 ST programs across 14 PLC models. \sysname achieves 94.76\% coverage, 96.42\% precision, and 81.67\% recall. It improves recall by 39.06 percentage points over the strongest baseline (SAIN). \sysname correctly adapts 74.07\% of hardware-dependent safety properties and preserves 92.47\% of unaffected properties. It detects bugs in 681 bug–PLC pairs, 21.17\% more than ICSQuartz extended with the same hardware profiles. The biggest improvements are observed on PLCs without observable runtime errors and for bugs that require multiple scan cycles. These results highlight the importance of considering program semantics and hardware constraints in PLC safety analysis. \sysname connects these aspects to discover safety violations that existing approaches miss.

\section*{Proactive Prevention of Harm}

\sysname helps PLC developers and vendors identify control logic that can issue commands outside documented operating bounds before deployment. We tested publicly available Structured Text programs offline in a software runtime.

Publishing these findings can help developers correct unsafe logic, but it may also help others identify weaknesses in similar deployments. Developers could also mistake a successful test for evidence that a program is safe under all operating conditions. To reduce that risk, \sysname links each hardware-aware check to its source code and vendor documentation and flags unresolved assumptions. We chose to publish because these checks give developers a way to investigate and correct potential violations before they affect PLC operators or equipment.
\section*{Data Availability}

To support reproducibility, we will release the SPECPLC
implementation, the exact software environment, hardware profiles,
prompt templates, generated oracle corpus, experiment configurations,
random seeds, raw per-run results, and analysis scripts under an
open-source license upon publication. An anonymized review artifact is
available at \url{https://anonymous.4open.science/r/specplc-432F/}.

Third-party PLC programs and vendor manuals will be distributed only
when their licenses permit redistribution. For materials that cannot
be redistributed, the artifact provides stable source URLs, document
versions and hashes, relevant page-level provenance, and scripts for
reconstructing the evaluation corpus.

\section*{Acknowledgments}

We used LLMs to assist with revising and improving the clarity of the text. The authors reviewed and revised the generated content to ensure technical accuracy 
and consistency with the research. The authors take full responsibility for the content and findings presented in this paper.

\bibliographystyle{IEEEtran}
\bibliography{refs}
\section*{Appendix}

\begin{table}[!h]
\centering
\caption{Executable safety property effectiveness.}
\label{tab:executable_sp}
\resizebox{\columnwidth}{!}{%
\begin{tabular}{@{}lrrrrrr@{}}
\toprule
\textbf{PLC Model} &
\begin{tabular}{@{}c@{}} \textbf{Exec.}\\\textbf{(\%)} \end{tabular} &
\begin{tabular}{@{}c@{}} \textbf{\#} \\ \textbf{Tests} \end{tabular} &
\begin{tabular}{@{}c@{}} \textbf{\# Ref.}\\ \textbf{Viol.} \end{tabular} &
\begin{tabular}{@{}c@{}} \textbf{Prec.} \\ \textbf{(\%)} \end{tabular} &
\begin{tabular}{@{}c@{}} \textbf{Rec.} \\ \textbf{(\%)} \end{tabular} &
\begin{tabular}{@{}c@{}} \textbf{F1} \\ \textbf{(\%)} \end{tabular} \\
\midrule
CompactLogix 5370 & 96.58 & 7702 & 432  & 70.44 & 98.70 & 82.21 \\
ControlLogix 5561 & 96.58 & 7703 & 433  & 70.46 & 98.70 & 82.22 \\
ControlLogix 5571 & 96.58 & 7703 & 433  & 70.46 & 98.70 & 82.22 \\
ControlLogix 5000 & 96.58 & 7703 & 433  & 70.46 & 98.70 & 82.22 \\
MicroLogix 1400   & 96.30 & 5512 & 360  & 73.95 & 99.45 & 84.83 \\
Modicon M221      & 96.17 & 5516 & 364  & 74.79 & 95.95 & 84.06 \\
Omron CJ1M        & 95.63 & 7362 & 372  & 76.60 & 95.27 & 84.92 \\
Omron CP2E        & 95.79 & 7358 & 368  & 75.81 & 99.49 & 86.05 \\
Siemens ET200SP   & 90.99 & 7652 & 382  & 73.10 & 93.70 & 82.13 \\
Siemens S7-1200   & 88.38 & 5660 & 1647 & 87.63 & 92.01 & 89.76 \\
Siemens S7-1500   & 97.80 & 2635 & 163  & 52.91 & 95.73 & 68.16 \\
Siemens S7-300    & 96.58 & 7703 & 433  & 70.46 & 98.70 & 82.22 \\
Wago 750-881      & 96.33 & 5516 & 1272 & 83.51 & 99.94 & 90.99 \\
Wago PFC200       & 95.98 & 5716 & 417  & 72.20 & 98.56 & 83.34 \\
\bottomrule
\end{tabular}%
}
\end{table}

\subsection*{Hardware Constraint Extraction} 

\sysname extracts hardware specifications from PLC and I/O module manuals primarily through static search over their text and tables. An LLM reviews statically extracted facts and recovers information missed during static extraction. An LLM proposal is accepted only if evidence replay locates the proposed value, its applicability scope, and its source page in the manual.

\mypara{Reliability of the Evidence Gate.} We independently reviewed 40 LLM proposals against their source manuals. Of these, 23 are supported, 8 are unsupported, 3 are ambiguous, and 2 are empty. The remaining 4 could not be reviewed. The evidence gate rejects all 8 unsupported and 3 ambiguous proposals. Rejection reasons include missing applicability scopes (7), mismatched timing rows (6), and nonexistent table cells (4). However, the gate also rejects 3 supported proposals. This conservative approach reduces the risk of accepting incorrect hardware facts at the cost of completeness.

\mypara{Comparison with LLM-Based Specification Generation.} AutoSpec and AutoSpec-HW use the same Qwen3.8-27B model to generate safety specifications directly and achieve average precision of 39.89\% and 58.48\% (Table ~\ref{tab:spec_generation}), compared with 96.42\% for \sysname. Together, these results show that \sysname does not rely on the LLM for the correctness of its safety properties. Program-level properties are derived deterministically, hardware facts are accepted only with verifiable evidence.

\end{document}